\documentclass[letterpaper,twocolumn,10pt]{article}
\usepackage{usenix2019_v3}
\usepackage[english]{babel}
\usepackage[utf8]{inputenc}
\usepackage[varqu]{zi4}
\usepackage{graphicx}
\usepackage{xcolor}
\usepackage{xspace}
\usepackage{array}
\usepackage{booktabs}
\usepackage[skip=4pt]{caption}
\usepackage{subcaption}

\usepackage{tikz}
\usepackage{url}

\usepackage{hyperref}
\usepackage{listings}
\usepackage{xcolor}

\definecolor{apicomment}{rgb}{0.16,0.56,0.24}
\definecolor{apitype}{rgb}{0.00,0.00,0.90}
\lstdefinestyle{apibox}{%
  basicstyle=\scriptsize\ttfamily,
  commentstyle=\color{apicomment},
  keywordstyle=\color{apitype},
  morecomment=[l]{//},
  keywords={ReplyMsg,Request,LogEntry,int,bool,void},
  columns=fullflexible, keepspaces=true, breaklines=false,
  aboveskip=0pt, belowskip=0pt, captionpos=b
}

\newcommand{\sysname}[0]{\texttt{vCheck}\xspace}
\newcommand{\eegoal}[0]{\emph{run reproduction}\xspace}
\newcommand{\ckptgoal}[0]{\mbox{\emph{exact version recovery}}\xspace}
\newcommand{\Para}[1]{\par\vskip 2pt plus 1pt\noindent\textbf{\textit{#1}}}

\newcommand*\circled[1]{\tikz[baseline=(char.base)]{
            \node[shape=circle,draw,inner sep=0pt] (char) {#1};}}

\definecolor{mycolor}{rgb}{0.122, 0.435, 0.698}
\newcommand{\hh}[1]{\textit{\textcolor{mycolor}{#1}}}
\newcommand{\defect}[1]{\mbox{Bug\##1}}

\makeatletter
\g@addto@macro\normalsize{%
  \abovedisplayskip=3pt plus 1pt minus 1pt
  \belowdisplayskip=3pt plus 1pt minus 1pt
  \abovedisplayshortskip=0pt plus 1pt
  \belowdisplayshortskip=2pt plus 1pt minus 1pt}
\makeatother
\makeatletter
\renewcommand\section{\@startsection{section}{1}{\z@}%
  {-2.5ex}%
  {2.3ex \@plus .2ex}%
  {\reset@font\large\bf}}
\makeatother

\makeatletter\renewcommand\subsection{\@startsection{subsection}{2}{\z@}{-2.25ex}{1ex \@plus .2ex}{\normalfont\large\bfseries}}\makeatother

\usepackage{enumitem}
\begin{document}

\date{}

\makeatletter
\renewcommand{\maketitle}{%
	\twocolumn[%
	\begingroup
	\centering
	{\Large\bfseries \sysname: Formally Verified Checkpointing for LLM Training\par}
	\vskip 0.7em
	{\normalsize Qinyu Xu,\ Jinkun Geng\textsuperscript{\textasteriskcentered},\ Weiyang Wang,\ Anirudh Sivaraman\par}
	\vskip 0.2em
	{\normalsize New York University \par}
	\vskip 0.2em
	{\small \texttt{\{qx774, jg7196, ww3086, anirudh\}@nyu.edu}\par}
	\endgroup
	\vskip 0.7em
	]%
}
\makeatother

\pagestyle{plain}
\maketitle
\begingroup
\renewcommand{\thefootnote}{\fnsymbol{footnote}}%
\footnotetext[1]{Jinkun Geng is the corresponding author.}%
\endgroup
\begin{abstract}
Large-scale LLM training jobs run across thousands of accelerators for weeks. Link flaps, hardware faults, and software crashes can routinely interrupt them. To avoid restarting from scratch, a job periodically checkpoints its state and resumes from the most recent snapshot after a failure. To checkpoint frequently without stalling training, recent checkpointers are \emph{asynchronous}: they save a checkpoint while training keeps running. This concurrency is where bugs hide. Such bugs are dangerous because an incorrect checkpoint restores without any error, so the job silently trains an incorrect set of model weights. Conventional testing cannot rule them out, because a bounded number of test cases cannot cover every interleaving and crash point.

We present \sysname, the first formally verified checkpointer for LLM training. \sysname verifies the efficient, asynchronous design instead of falling back to a synchronous one, which is arguably easier to verify. It isolates the checkpointer from the training stack through a narrow byte-level interface, and its machine-checked proof in Lean covers the Go code that actually runs as part of the asynchronous checkpointer. The proof guarantees that recovery returns a checkpoint such that resuming the crashed job from this checkpoint leads to the same output as a crash-free run. The proof also uncovered bugs in \sysname that extensive testing could have missed. On four models of up to 13 billion parameters, \sysname checkpoints every iteration while keeping the training throughput of dense models within 2\% of a run without checkpointing,  and it matches or outperforms three state-of-the-art checkpointers, none of which is verified. \sysname will be open-sourced.

\end{abstract}
\section{Introduction}
\label{sec:intro}

Training a modern large language model (LLM) requires tens of thousands of accelerators running in concert for months consecutively~\cite{nsdi24-megascale}. At this scale, failures are the common case, not the exception. Link flaps, GPU and memory faults, and node crashes routinely interrupt long-running jobs: Meta reports 419 unexpected interruptions over a single 54-day run of Llama~3~\cite{meta-failure}, and others report comparable rates~\cite{alibaba-failure,nsdi24-megascale}. 

Checkpointing is the last line of defense against these failures: a job periodically saves its training state and, after a failure, resumes from the latest checkpoint instead of restarting from scratch. 
This defense rests on an implicit assumption: each checkpoint captures a consistent training state at an iteration boundary, and recovery restores that exact state.
With synchronous checkpointing (e.g., PyTorch's \texttt{torch.save}), training pauses until the save completes, so the assumption reduces to correctly serializing and deserializing a fixed training state.
This simplicity comes at a cost: frequent synchronous checkpoints waste scarce GPU resources because GPUs sit idle throughout each save.
Recent systems therefore use \emph{asynchronous checkpointing}~\cite{fast21-checkfreq,sosp23-gemini,datastates-llm,nsdi26-checkmate,torch-async-checkpoint}.
They capture a snapshot of the training state, then replicate it or write it to storage in the background while training continues.

This asynchrony puts the consistency assumption at risk. 
Checkpointing bugs are particularly subtle when recovery accepts an inconsistent checkpoint without error. 
We analyzed the code of PyTorch's \texttt{torch.async\_save}, wrote targeted tests, and found four bugs that conventional tests miss (\S\ref{sec:background}).
For example, we captured a case where a crash mid-save can mix the saved states from steps~$N$ and~$N{+}1$ and then PyTorch restores the mixed checkpoint without error, so the job resumes from a state it never reached.
In such cases, \emph{an incorrect checkpoint is even worse than no checkpoint}:
a job with no checkpoint knows it must start over, whereas restoring an incorrect checkpoint silently wastes GPU time training from a corrupted state.

Testing cannot rule out such bugs because it cannot enumerate all executions: every interleaving of training steps, checkpoint operations, and crashes is a distinct execution, and there are far too many cases. 
A test suite covers only the executions it happens to trigger, and bugs in any other go undetected. Ruling them out requires an argument that covers \emph{every execution}, an argument only formal verification provides. A machine-checked proof establishes that an implementation is correct under all interleavings and crashes, with no case skipped. Formal verification has already been applied to file systems, distributed systems, and transaction libraries~\cite{sosp17-dfscq,sosp15-ironfleet,osdi23-vmvcc}. However, to our knowledge, no checkpointing system for LLM training has been verified.

We present \sysname, the first formally verified checkpointing system for LLM training. 
\sysname treats performance and correctness both as first-class goals.
We build and verify an asynchronous checkpointer, rather than fall back to a synchronous one that is easier to verify but stalls training.

\Para{System overview and verification boundary.}
At a high level, a training job runs as many \emph{trainer} processes, each holding one partition of the training state. \sysname pairs each trainer with its own checkpointer, which saves that trainer's partition and replicates it to peer machines while training continues.
To make such a design verifiable, we decouple the checkpointer from the training stack. The training stack is large, unverified, and rapidly evolving, so \sysname does not reason about it. The checkpointer runs as a standalone process that interacts with training only through a narrow, byte-level interface: a trainer hands over its partition as bytes, and the checkpointer must later return exactly those bytes.
Behind this interface, we verify \sysname's Go implementation, including its RDMA data plane, with a machine-checked proof in Lean. The proof establishes that, across all executions, recovery returns to each trainer exactly the bytes it saved, all at a single common version. This guarantee yields an end-to-end theorem: a resumed job goes through exactly the same states as an uninterrupted run.

In general, \sysname incorporates three design ideas.

\Para{Idea 1: Chandy-Lamport with version control.}
\sysname builds on the classical Chandy-Lamport snapshot algorithm~\cite{chandy-lamport}, which records a \emph{global cut} of a running distributed system without pausing its execution. Here, a \emph{marker} ends each stream of checkpoint data, so training never waits behind a global barrier. We extend the algorithm with \emph{version control} (\S\ref{sec:sys-design}): every checkpoint carries a version number, which keeps successive checkpoints apart even when they overlap.

\Para{Idea 2: Refinement from the protocol to the Go code.}
The algorithm abstracts away threads on each machine and communication among machines, but does not prevent implementation bugs.
\sysname's proof therefore proceeds in two layers.
We first prove, for an abstract protocol model, that the checkpointer saves valid states that can resume the crashed job.
We then prove that our Go implementation, with concurrent threads and shared memory, refines this model (\S\ref{sec:proof}).

\Para{Idea 3: Ownership reasoning for RDMA.}
To maximize communication performance, \sysname replicates checkpoints across machines using one-sided RDMA. Prior work provides a hardware-validated model of RDMA~\cite{oopsla24-rdma} but does not connect it to code in a real programming language. We therefore build a verified RDMA library for Go on top of this model (\S\ref{sec:rdma}). Because a one-sided RDMA write lands in a peer's memory without involving the peer's CPU, the library's specifications track who owns each memory region while a write is in flight, extending the refinement proof to the data plane. \looseness=-1

\Para{Our contributions.} \sysname contributes in three ways.

(1) \sysname is \emph{verified}. It is the first checkpointer for LLM training with a machine-checked proof. The proof covers the Go code that runs, not an abstract model. Specifically, \sysname uses Goose~\cite{goose} to translate the Go implementation into Lean; the Go implementation specifies how the checkpointer replicates the trainers' state without a global barrier (\S\ref{subsec:sd-replication}) and how it asynchronously persists it to disk (\S\ref{subsec:sd-disk}). \sysname also connects the prior RDMA model~\cite{oopsla24-rdma} to the checkpointer's Go code and provides a verified and reusable RDMA library (\S\ref{sec:rdma}).

(2) \sysname is \emph{efficient}. It retains the asynchronous design of state-of-the-art checkpointers and takes checkpointing off the critical path of training. We integrate \sysname with PyTorch and support different parallelism strategies such as data, pipeline, and expert parallelism. Our evaluation (\S\ref{sec:eval-comparison}) shows that \sysname can checkpoint \emph{every iteration} while keeping dense-model training throughput within 2\% of a checkpoint-free run, and it matches or outperforms three state-of-the-art checkpointing systems, none of which is verified. 

(3) \sysname's formal proof \emph{catches real bugs}. Our proof exposes bugs that testing misses. Throughout development, we tested \sysname with conventional approaches: unit tests, a cluster simulator, and fault injection. These approaches all missed subtle bugs in replication, disk persistence, and recovery, whereas \sysname's proof uncovered them (\S\ref{subsec:bugs}).

\section{Background and Motivation}

\label{sec:background}

\Para{Efficient checkpointing requires asynchrony.}
A distributed training job runs across multiple processes, which we call \emph{trainers}, each holding a \emph{partition} of the training state.
To resume training after a failure, trainers periodically save a \emph{checkpoint} consisting of all partitions from the same training step.
The simplest implementation, \emph{synchronous checkpointing}, pauses training until all trainers finish saving their partitions, leaving GPUs idle.
Checkpointing less frequently reduces these stalls but forces trainers to repeat more computation after a failure, potentially wasting millions of dollars in GPU time~\cite{nsdi26-checkmate}.
Synchronous checkpointing thus forces a trade-off between GPU time lost to checkpointing stalls and GPU time lost to repeated computation.
To break this trade-off, recent checkpointing systems, or \emph{checkpointers}, adopt \emph{asynchronous checkpointing}~\cite{fast21-checkfreq,sosp23-gemini,datastates-llm,nsdi26-checkmate}, which overlaps checkpoint writes with training.

\Para{Asynchrony puts correctness at risk.}
Asynchronous checkpointing improves efficiency at the cost of greater implementation complexity, which leaves more room for bugs. 
We examine PyTorch's recent experimental feature, \texttt{torch.async\_save}~\cite{torch-async-checkpoint}, which eliminates much of the overhead in prior synchronous checkpointing.
Despite extensive testing and use by the PyTorch community, we independently discovered and reproduced four bugs in its checkpointing code.
Table~\ref{tab:torch-bugs} summarizes our findings; the PyTorch community has since confirmed one of them~\cite{pytorch-issue-191391}, while other developers have independently reported the others~\cite{pytorch-issue-204632,torchtitan-pr-5989}.
At a high level, all of these bugs stem from concurrency between the trainer and the checkpointer. Handling such concurrency is difficult for developers, as a single oversight can introduce subtle bugs that evade even extensive testing.

\begin{table}[!t]
  \centering
  {\small
    \begin{tabular}{@{}p{0.022\linewidth}@{\hspace{0.02\linewidth}}>{\raggedright\arraybackslash}p{0.22\linewidth}@{\hspace{0.02\linewidth}}>{\raggedright\arraybackslash}p{0.73\linewidth}@{}}
      \toprule
      \textbf{\#} & \textbf{Bug} & \textbf{What happens} \\
      \midrule
      1 & Crash mid-save \newline {\small\hh{consistency}}
        & Filenames carry rank and counter, never the step. A crash mid-save leaves files of steps $N$ and $N{+}1$ side by side, and restoring them raises no error. \\
      \addlinespace
      2 & Unordered staging \newline {\small\hh{consistency}}
        & The stager copies state on its own GPU stream without waiting for the optimizer step, so a checkpoint can mix pre-step and post-step state. \\
      \addlinespace
      3 & Dead writer thread \newline {\small\hh{completeness}}
        & An I/O error kills a writer; \texttt{join()} returns normally and nothing compares files written against files requested. \texttt{save} succeeds, \texttt{load} fails. \\
      \addlinespace
      4 & Undetectable partial save \newline {\small\hh{completeness}}
        & Commit can return with no index and no expected count; load rebuilds each shape from the files present. A finished and a half-finished save are indistinguishable. \\
      \bottomrule
    \end{tabular}
  }
  \caption{Bugs in PyTorch's checkpointing code and the property each one violates. \hh{Consistency}: a trainer restores exactly the bytes it saved at that step. \hh{Completeness}: a checkpoint reported as saved contains every trainer's part.}
  \label{tab:torch-bugs}
\end{table}

\Para{Formal verification can help in ruling out such bugs.}
The bugs in Table~\ref{tab:torch-bugs} put training correctness at risk.
They either prevent recovery or cause a job to resume from a state the original run never reached, compromising both the training outcome and its reproducibility. 
Testing for these bugs is challenging for two reasons.
First, the bugs are hard to \emph{trigger}.
Each requires a precisely timed crash (\defect{1}, \defect{4}), I/O error (\defect{3}), or overlap between a save and an optimizer step (\defect{2}).
Tests rarely encounter these conditions, but long training runs eventually do.
Second, even when a test triggers a bug, its effects are hard to \emph{observe} (e.g., \defect{1}, \defect{4}): a wrong checkpoint restores without error, so the test passes and the bug goes unnoticed unless the test compares the restored and saved states bit for bit.

In general, conventional testing does not rule out every bug because it covers only a limited set of possible executions. \emph{Formal verification} takes a different path. Its specification quantifies over every possible execution, whatever the interleaving of checkpointing and training and wherever a crash occurs. A machine-checked proof then establishes that the implementation meets this specification, with none of the gaps a pen-and-paper proof may hide.
Hence, formal verification presents an attractive approach to building a correct checkpointer for LLM training systems. \looseness=-1

\Para{Formally verifying a checkpointer is challenging.}
Verifying checkpointing takes more than writing a proof for existing code.
We must identify a set of properties that together guarantee checkpoint correctness and prove that an efficient implementation satisfies them.
The performance requirement rules out simpler designs, such as synchronous checkpointing, that ease verification at the expense of GPU utilization.
Verifying an asynchronous checkpointer presents four challenges. 
\begin{enumerate}[leftmargin=1em, labelsep=0.3em, nosep]
    \item The checkpointer sits inside a large, unverified training stack. We must define a \emph{verification scope} narrow enough to make the proof tractable yet broad enough to guarantee correct recovery (\S\ref{subsec:sd-trainer}).
    \item Without a global barrier, checkpointers advance independently and each overwrites old checkpoint versions. Yet at least one complete version must survive at all times (\S\ref{subsec:sd-replication}).
    \item The proof must cover the implementation, where message interleavings across machines interact with concurrent threads on each machine. It must also account for memory copies and disk writes performed without locks (\S\ref{sec:proof}).
    \item Modern LLM training systems rely on RDMA for high-speed communication, and a verified checkpointer must follow suit. The proof must cover one-sided RDMA writes that modify a peer's memory without involving its CPU. Existing RDMA models (e.g., RDMA\textsuperscript{TSO}~\cite{oopsla24-rdma}) lack a connection to a real programming language, so we must bridge them to the checkpointer's Go implementation (\S\ref{sec:rdma}).
\end{enumerate}

\Para{Our approach.}
We address these four challenges by designing and implementing \sysname, the first formally verified checkpointer for LLM training.
Prior work~\cite{fast21-checkfreq,sosp23-gemini,datastates-llm,nsdi26-checkmate,torch-async-checkpoint} has made asynchronous checkpointing efficient but leaves correctness to testing.
Our study of PyTorch highlights testing's limitations in detecting subtle concurrency bugs.
\sysname retains the efficiency of asynchronous checkpointing while providing a machine-checked proof that its implementation saves and restores the training state correctly.

\section{System Design}
\label{sec:sys-design}

\sysname aims to match or exceed the performance of existing checkpoint frameworks and tolerate the same failure classes (trainer crashes, machine failures, and cluster-wide outages), while formally verifying the checkpointing path. Our goal is to prove that the training process correctly saves and recovers the state it needs, independent of the training library. We therefore decouple the \textit{checkpointer} from the training process through a narrow byte-level interface (\S\ref{subsec:sd-trainer}). This handoff defines the verification boundary and lets the checkpointer save checkpoints while training proceeds.  

\sysname supports per-iteration checkpointing and tolerates machine failures by replicating checkpoints to peer nodes' DRAM without global barriers (\S\ref{subsec:sd-replication}, \S\ref{subsec:sd-recovery}).
To survive cluster-wide failures that destroy all in-memory replicas, \sysname also periodically writes checkpoints to persistent storage (\S\ref{subsec:sd-disk}).
Both paths run concurrently with training and are verified (\S\ref{sec:proof}).

\begin{figure*}[!t]
  \centering
  \includegraphics{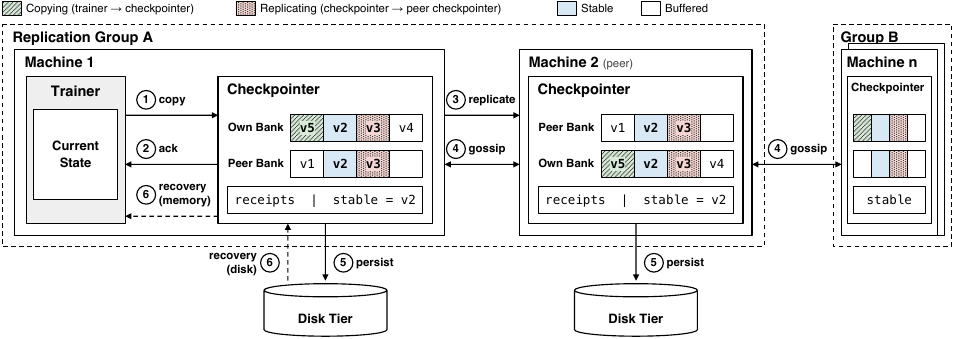}
  \caption{Architecture and checkpoint lifecycle of \sysname.}
  \label{fig:sd-overview}
\end{figure*}

\Para{Overview.} Figure~\ref{fig:sd-overview} illustrates \sysname's architecture. As mentioned, \sysname runs a standalone \emph{checkpointer} process alongside each GPU's training process (the \emph{trainer}).
Across the cluster, checkpointers on distinct machines are organized into replication groups of $m$ machines, where each checkpointer keeps replicas of its trainer's state on the other $m - 1$ peers in its group.
\sysname stores checkpoints in two tiers: a fast in-memory tier for frequent checkpoints and a durable storage tier for cluster-wide failures.
For the in-memory tier, each checkpointer pre-allocates one \emph{bank} for its local trainer's checkpoints and one for each peer whose checkpoints it replicates.
Each bank is a ring buffer of $L$ \emph{slots}, where the ring length~$L$ is the number of recent checkpoints the bank can hold.

Periodically during training, the job produces a new checkpoint \emph{version}, which captures the global state of all trainers needed to recover the job.
Under parallelism strategies such as ZeRO, pipeline, and expert parallelism, training spans multiple trainers, so each version is split into \emph{partitions} across them.
To tolerate trainer crashes and machine failures without stalling training, each trainer copies its partition into a local slot lent by the checkpointer~(\circled{1}), and the checkpointer marks the slot \emph{completed} after the trainer returns it~(\circled{2}).
The checkpointer then replicates the completed partition asynchronously to its $m - 1$ peers~(\circled{3}).
To keep an in-memory checkpoint consistent and complete (Table~\ref{tab:torch-bugs}) despite asynchronous replication and slot reuse, each partition stream ends with a versioned marker; upon receiving it, the peer marks the replica completed and records a \emph{receipt}.
Each checkpointer maintains a local \texttt{stable} watermark, the newest version whose partitions are all replicated across the cluster.
Checkpointers gossip their receipts and \texttt{stable} values, letting peers reuse older slots~(\circled{4}).
Meanwhile, to survive cluster-wide outages, each checkpointer writes completed partitions to persistent storage in the background at every $k$-th version~(\circled{5}).
After a failure, \sysname restores the newest complete version from memory or disk~(\circled{6}).

\subsection{Trainer-to-Checkpointer Handoff \texorpdfstring{(\protect\circled{1}\,\protect\circled{2})}{(1,2)}}
\label{subsec:sd-trainer}

\sysname defines a narrow interface between the trainer and the
checkpointer. The trainer requests and returns slots over a local
control channel and hands off each partition as opaque bytes. This
handoff defines the verification boundary: we verify that the
checkpointer preserves and recovers the bytes the trainer submits~(\S\ref{sec:proof}).

To avoid intermediate copies, the trainer writes its partition directly
into a shared-memory slot (\texttt{mmap} via \texttt{memfd}) owned by the checkpointer~(\circled{1}). Before lending a slot, the checkpointer marks it \emph{incomplete} and grants the trainer exclusive access. When the trainer returns the slot, the
checkpointer marks it \emph{completed} and acknowledges the
return~(\circled{2}). Only completed slots are available for
replication, persistence, and recovery.

Decoupling the trainer from the checkpointer allows replication and persistence to proceed while training continues, but both processes still share hardware.
Copying from GPU memory into the slot uses PCIe bandwidth shared with training collectives.
To reduce contention, the trainer issues fixed-size copies on a dedicated CUDA stream at a capped rate and waits for the copy to finish before the next optimizer step modifies the model state.
A lower copy rate leaves more PCIe bandwidth for training but delays the handoff (\S\ref{sec:eval-overlap}).

\subsection{Barrier-Free Replication \texorpdfstring{(\protect\circled{3}\,\protect\circled{4})}{(3,4)}}
\label{subsec:sd-replication}
In step~\circled{3}, each checkpointer streams its completed partition to peer banks in its group.
Because each bank holds up to $L$ versions, a checkpointer can start replicating version~$v+1$ before $v$ finishes, so a receiver may see chunks from several versions arrive from the same peer.
To keep these versions apart, we draw on the classical Chandy-Lamport snapshot algorithm~\cite{chandy-lamport} and extend it with \emph{version control}.
Specifically, each checkpointer writes a completed partition's chunks into the corresponding slot in each peer's bank; once the whole partition has been sent, it sends an end-of-partition marker carrying the version number, telling the peer that its copy of that partition is complete.
We transmit partitions with one-sided RDMA writes and implement the marker as an RDMA write with immediate, which reaches the peer only after all earlier writes on the same connection have completed.

Barrier-free replication risks \emph{premature slot reuse}.
Since each bank has $L$ slots, versions~$v$ and~$v+L$ share the same slot.
This sharing becomes problematic when a slow peer delays replication long enough. 
If a checkpointer needs the slot for version~$v+L$ while $v$ is still the newest replicated version, then reusing this slot would overwrite a partition of $v$ and remove all complete checkpoints. 
The checkpointer therefore needs to wait until it confirms that a newer version is fully replicated. \looseness=-1

To confirm replication without a global barrier, checkpointers gossip receipts~(\circled{4}): when a checkpointer finishes storing a partition, it records a receipt identifying the partition and its version and propagates its known receipts to peers via gossip.
A checkpointer considers a version fully replicated once it sees a receipt for every copy of every partition.
It uses a local \texttt{stable} variable to track the newest such version.
The checkpointer frees a slot only when \texttt{stable} advances past the version in that slot.
Because checkpointers advance \texttt{stable} asynchronously, one checkpointer may free a slot for version~$v$ while another still records $\texttt{stable} = v$.
We prove in \S\ref{subsec:v-proto} that at least one complete checkpoint remains in memory even when checkpointers disagree on \texttt{stable}.

\subsection{Coordination-Free Disk Persistence \texorpdfstring{(\protect\circled{5})}{(5)}}
\label{subsec:sd-disk}

In-memory replicas protect training from the most common failures. 
To also support recovery from a catastrophic failure that wipes out all in-memory replicas, each checkpointer periodically writes the completed partitions it holds to persistent storage~(\circled{5}).
Each partition goes into a separate file that starts with a header recording the partition identifier, version number, and length, followed by the raw bytes.

Within the checkpointer, persisting to the hard drive must not lock the checkpointer, so long-running disk I/O does not stall trainer handoffs.
This asynchrony creates a premature reuse risk similar to the one described in \S\ref{subsec:sd-replication}.
A later checkpoint could reuse the slot being written to the disk, overwriting bytes that the writer has yet to read.

To prevent such errors, once a version~$v$ is ready to be written to disk, the checkpointer withholds its receipts for~$v$ and all newer versions until $v$ has been written.
This mechanism keeps \texttt{stable} from advancing past~$v$, preventing peers from reusing $v$'s slots.
A background writer thread then \emph{pins} $v$'s slot so that other local operations cannot overwrite it. 
The thread then streams the slot's contents to disk, and unpins it once the write completes, after which the withheld receipts are released. 
We later detail in \S\ref{subsec:v-challenges} how we prove this asynchronous persist is safe via fractional slot ownership.

\subsection{Two-Tier Recovery \texorpdfstring{(\protect\circled{6})}{(6)}}
\label{subsec:sd-recovery}

After a failure, \sysname launches a separate recovery process with two verified recovery tiers~(\circled{6}).
It restores the entire checkpoint from memory when a complete version survives across the cluster, and falls back to disk otherwise.

\Para{Recovering from memory.}
The recovery process collects the \texttt{stable} values of all reachable checkpointers and selects the largest one,~$v$.
If the trainer crashed but the checkpointer survived, the local checkpointer serves the partition directly from memory.
Otherwise, for instance, after a full machine crash, peers in the replication group supply replicas of the crashed partition.
The recovery process requests the completed partitions for~$v$ from all reachable checkpointers until it has one replica of every partition, and each restarted trainer then loads its own partition directly.

\Para{Recovering from disk.}
If memory recovery cannot assemble a complete checkpoint, the recovery process falls back to on-disk versions. 
It scans the storage directory for checkpoint files. 
It accepts a file only if its header parses and the file contains exactly the number of bytes specified in the header, since a crash potentially truncates the write process. 
The recovery process then picks the newest checkpoint version that has a complete file for every partition and restores it.

\section{Verifying the Checkpointing Protocol}
\label{sec:proof}

Our decoupling design keeps \sysname off the training critical path, but creates intricate concurrent interleavings where corner-case bugs can silently corrupt recovery.
When a failure interrupts distributed training, the resumed job must reach the same state as the uninterrupted run at every later step, provided the two runs make the same nondeterministic choices (e.g., the order in which a GPU sums floating-point values). We call this end-to-end property \eegoal.
In \S\ref{subsec:v-chain}, we decompose \eegoal into a chain of guarantees that isolates the checkpointer from the training stack, which we do not verify.
We state the checkpointer's guarantee in \S\ref{subsec:v-spec} and prove it across two layers: an abstract protocol specification in \S\ref{subsec:v-proto} and our concurrent Go implementation in \S\ref{subsec:v-challenges}.
Finally, in \S\ref{subsec:v-tcb}, we compose the checkpointer's guarantee with the remaining responsibilities in Lean to prove end-to-end \eegoal and state our trusted computing base.

\subsection{Chain of Guarantees}
\label{subsec:v-chain}

\begin{figure}[t]
  \centering
  \includegraphics[width=\linewidth]{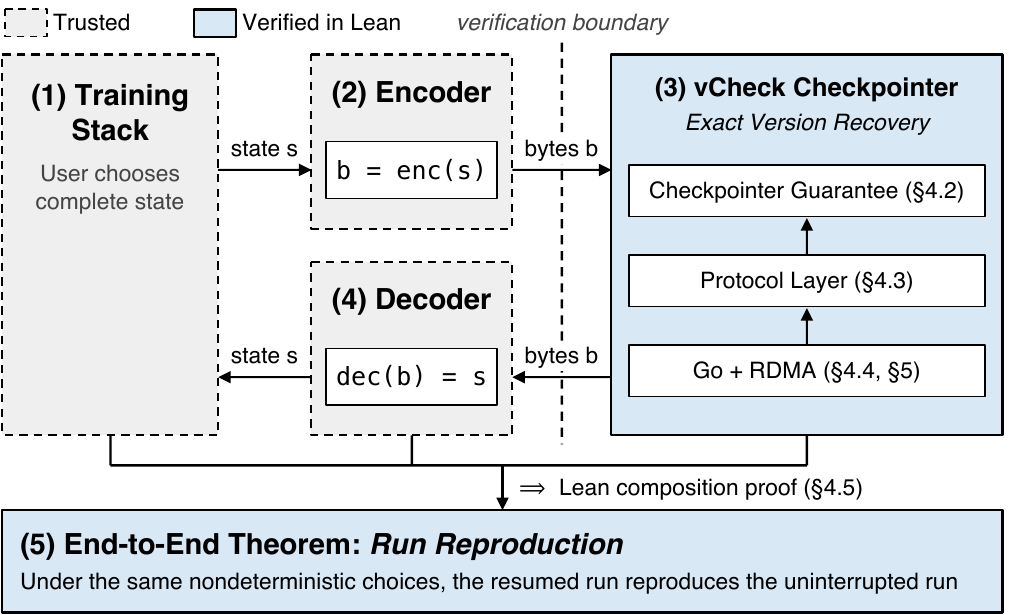}
  \caption{Chain-of-guarantees proof structure. Dashed boxes are trusted components; solid boxes are verified in Lean.}
  \label{fig:chain}
\end{figure}

The trainer evolves rapidly and lies beyond our verification scope.
We therefore adopt a \emph{chain of guarantees} that isolates the checkpointer behind a byte-level interface and assigns clear ownership of each end-to-end responsibility.

As shown in Figure~\ref{fig:chain}, we decompose \eegoal into five responsibilities: (1)~the user chooses the checkpointed state to include all the state that later recovery requires; (2)~a short Python helper encodes that state into bytes; (3)~our formally verified checkpointer stores, replicates, and recovers those exact bytes; (4)~a short Python helper decodes the recovered bytes back into training state and loads it into the training engine; and (5)~a Lean composition proof combines trusted components~(1), (2), and~(4) with the verified checkpointer~(3) to prove the end-to-end \eegoal theorem.
Through this decomposition, responsibility~(1) hides the training stack's complex internals behind a state-machine model over the checkpointed state, and the Python helpers in~(2) and~(4) narrow the interface between training and the checkpointer~(3) to opaque bytes.
Based on this decomposition, we focus on verifying the checkpointer's correctness.

\subsection{Checkpointer Guarantee}
\label{subsec:v-link}
\label{subsec:v-spec}

For responsibility~(3), we first establish the correctness goal for our verified checkpointer.
To state this goal independently of the training stack~(1), we represent the bytes handed across the boundary by trainer~$p$ at version~$v$ with a function $\mathit{oracle}(p, v)$.
Upon recovery from either memory or disk, every trainer~$p$ must recover the exact bytes $\mathit{oracle}(p, v)$ for a single version~$v$.
We call this property \ckptgoal.
We state the top-level theorem we prove for \sysname.

\Para{Theorem: \ckptgoal.}
\sysname guarantees \ckptgoal across both recovery tiers at any point during execution.
\begin{list}{}{\setlength{\leftmargin}{1em}\setlength{\topsep}{2pt}\setlength{\itemsep}{2pt}\setlength{\parsep}{0pt}}
\item \emph{Memory tier.} If some surviving checkpointer records $\texttt{stable} = v > 0$ and every partition has at least one surviving holder, memory recovery returns $\mathit{oracle}(p, V)$ for every trainer~$p$ at some version $V \ge v$.
\item \emph{Disk tier.} If some version has a fully written file on disk for every trainer, disk recovery returns $\mathit{oracle}(p, V)$ for every trainer~$p$, where $V$ is the newest such version.
\end{list}

\noindent Note that a crash discards failed checkpointers' memory and may truncate a new file being written.
Because both tiers depend only on surviving memory and fully written files, and the theorem holds at any point during execution, it covers a crash at any point without modeling crashes as separate steps.

Proving this theorem directly over concurrent threads, locks, network calls, and disk writes is challenging because distributed message interleavings and single-node concurrency interact at every step.
We split the proof into two layers~\cite{sosp15-ironfleet}.
First, we prove \ckptgoal over an abstract distributed protocol (\S\ref{subsec:v-proto}).
We then prove that every step of our concurrent Go implementation refines a valid protocol step (\S\ref{subsec:v-challenges}).

\subsection{Protocol Layer}
\label{subsec:v-proto}

At the protocol layer, we model the whole cluster as a global \emph{configuration}~$C$ comprising each checkpointer's state and the in-flight messages.
Starting from an empty configuration, each atomic step executes any enabled checkpointer action from Figure~\ref{fig:sd-overview} in arbitrary order, so the reachable configurations cover all message delays and asynchronous I/O schedules.

Proving \ckptgoal by induction over~$C$ requires an invariant that survives every step, yet \ckptgoal alone is not inductive: knowing that~$C$ currently holds a recoverable checkpoint does not guarantee that in-flight chunks carry uncorrupted bytes or that gossiped receipts reflect real replicas.
We therefore strengthen \ckptgoal into an inductive \emph{cluster invariant} that rules out both \emph{consistency} and \emph{completeness} bugs from Table~\ref{tab:torch-bugs}.
Because the cluster invariant holds initially, is preserved by every protocol step, and implies \ckptgoal, \ckptgoal holds at every step of execution.
Specifically, consistency prevents trainer~$p$ from loading corrupted or mixed-version bytes instead of $\mathit{oracle}(p, v)$, while completeness ensures trainer~$p$ never lacks its corresponding partition~$p$.
Table~\ref{tab:cluster-inv} summarizes the invariant's four core properties.

\begin{table}[t]
  \centering
  {\small
    \begin{tabular}{@{}>{\raggedright\arraybackslash}p{0.26\linewidth}>{\raggedright\arraybackslash}p{0.70\linewidth}@{}}
      \toprule
      \textbf{Property} & \textbf{Invariant over configuration~$C$} \\
      \midrule
      Slot integrity \newline {\footnotesize\hh{consistency}}
        & Every completed slot for partition~$p$ and version~$v$ holds $\mathit{oracle}(p, v)$. \\
      \addlinespace[2pt]
      Disk integrity \newline {\footnotesize\hh{consistency}}
        & Every complete disk file for $(p, v)$ was written from a completed slot and holds $\mathit{oracle}(p, v)$. \\
      \addlinespace[2pt]
      Receipt soundness \newline {\footnotesize\hh{completeness}}
        & Until checkpointer~$c$'s \texttt{stable} passes~$v$, every recorded or in-flight receipt for $(p, v)$ at~$c$ corresponds to a completed slot at~$c$. \\
      \addlinespace[2pt]
      Stable-version retention \newline {\footnotesize\hh{completeness}}
        & If any checkpointer records $\texttt{stable} = v$, every holder assigned a partition of~$v$ keeps it in a completed slot until its own \texttt{stable} passes~$v$. \\
      \bottomrule
    \end{tabular}
  }
  \caption{Core properties of the inductive invariant over configuration~$C$ and the checkpoint property each one enforces.}
  \label{tab:cluster-inv}
\end{table}

All four properties hold in the initial empty configuration and are preserved by every protocol step.
While the two consistency properties follow directly from slot pinning, proving completeness is more subtle. Checkpointers advance \texttt{stable} without global barriers: once a fast peer's \texttt{stable} surpasses~$v$, it may free~$v$'s slot even while a slower peer still records $\texttt{stable} = v$, leaving~$v$ incomplete.
Our proof shows that, despite these asynchronous watermarks, memory always holds at least one complete checkpoint.
The argument has two steps.
First, a checkpointer advances \texttt{stable} to a newer version~$v'$ only after it has seen a receipt for every copy of every partition of~$v'$.
By \emph{receipt soundness}, each of these copies is completed and stays in place until the checkpointer holding it passes~$v'$, so advancing \texttt{stable} preserves \emph{stable-version retention}.
Second, let $V$ be the largest \texttt{stable} value across the cluster.
No checkpointer's \texttt{stable} has passed~$V$, so by \emph{stable-version retention} every copy of every partition of~$V$ is still kept in a completed slot, and by \emph{slot integrity} each copy holds the correct bytes; hence $V$ is complete in memory.
Together with \emph{disk integrity} for the disk tier, this establishes \ckptgoal at the protocol layer.

\subsection{Implementation Layer}
\label{subsec:v-challenges}

At the implementation layer, we prove that our concurrent Go implementation \emph{refines} the protocol layer, meaning every execution corresponds to a sequence of valid steps on~$C$. The code therefore inherits \ckptgoal from \S\ref{subsec:v-proto}.
We translate the Go code into Lean with Goose~\cite{goose} and verify it in a Lean~4 port of Grove~\cite{sosp23-grove}. 

To make the refinement proof modular, the Go implementation mirrors the protocol in three layers: each protocol step is a pure \emph{transition function} in Go, each \emph{operation} wraps a transition function with locking and I/O, and each checkpointer runs concurrent loops that repeatedly invoke these operations.

Following this structure, we verify the code in three phases.
First, we prove that each transition function produces the same result as the protocol step it implements.
Next, we represent the configuration~$C$ as \emph{ghost state}, which is never materialized by the running code and exists only in the proof~\cite{sosp23-grove}.
We prove that each operation, run on its own, advances this ghost~$C$ by exactly the protocol step that its transition function implements.
Because the protocol layer shows that every protocol step preserves the properties in Table~\ref{tab:cluster-inv}, these properties hold of the ghost~$C$ throughout every execution.
Last, a checkpointer runs many operations concurrently on shared state, so we prove that each operation takes effect atomically.
Each checkpointer guards its state with a mutex~\texttt{ckpt.mu} and attaches a \emph{lock invariant}, a property that holds whenever the lock is free.
Here, the lock invariant states that the checkpointer's Go state agrees with its part of the ghost~$C$.
An operation may break this agreement only while it holds the lock and must restore it before releasing the lock, so every operation sees a consistent state.
Two accesses to bank memory happen without holding \texttt{ckpt.mu}; we detail each below.

\Para{Lending slots to the trainer.}
In step~\circled{1}, the trainer writes a lent slot without holding \texttt{ckpt.mu}.
Because lending marks the slot \emph{incomplete}, no operation reads it while it is lent, and a trusted shared-memory handoff primitive returns its contents to the checkpointer when the trainer hands it back (\S\ref{subsec:v-tcb}).

\begin{figure}[t]
  \centering
  \includegraphics[width=\linewidth]{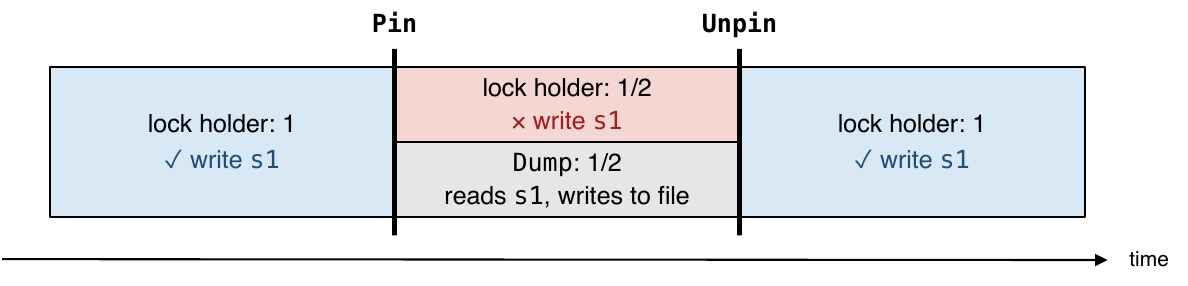}
  \caption{Fractional ownership during lock-free disk persistence of slot~\texttt{s1}.}
  \label{fig:v-challenge}
\end{figure}

\Para{Dumping to disk without locks.}
In step~\circled{5}, \texttt{Dump} writes a slot to disk without holding \texttt{ckpt.mu} (\S\ref{subsec:sd-disk}).
We prove this unlocked write is safe with fractional ownership, which uses proof-only ghost state to track each bank slot's ownership without any runtime lock.
Mutating a slot requires full permission~$1$, while two~$1/2$ fractions each grant read-only access.
Specifically, as shown in Figure~\ref{fig:v-challenge}, before \texttt{Dump} runs, we call \texttt{Pin}.
\texttt{Pin} acquires \texttt{ckpt.mu}, splits the target slot's full permission into two halves, gives one half to \texttt{Dump}, keeps the other half under \texttt{ckpt.mu}, and releases the lock, so concurrent threads can continue accessing all other bank slots and protocol state.
While \texttt{Dump} writes the file using its~$1/2$, any thread acquiring \texttt{ckpt.mu} holds only the remaining~$1/2$ for that pinned slot and cannot overwrite it.
After \texttt{Dump} finishes, we call \texttt{Unpin}, which re-acquires \texttt{ckpt.mu} and reunites both halves to establish \emph{disk integrity}.

\subsection{End-to-End Theorem}
\label{subsec:v-tcb}
As the final step~(5), we chain \ckptgoal~(3) with the encode--decode round-trip of~(2) and~(4) to show that after a failure, every trainer resumes from exactly the state it saved at a single version~$v$.
Because the state chosen in~(1) includes everything that later training steps read, each later step depends only on this state and nondeterministic choices.
From these, we prove the end-to-end \eegoal theorem in Lean.
If the resumed job makes the same nondeterministic choices as the uninterrupted run, then resuming from version~$v$ and running $k$ more steps produces exactly the same state at every trainer as step~$v + k$ of the uninterrupted run. 
Specifically, we model training in Lean as an abstract state machine outside Grove, set $\mathit{oracle}(p, v)$ to trainer~$p$'s encoded state at step~$v$, and prove \eegoal for this state machine. We later test this theorem in \S\ref{sec:eval-exact} by running training in deterministic mode, and show that the trainer states and loss from the resumed run match the uninterrupted run exactly.

\Para{Trusted computing base.} The theorem's soundness relies on the following trusted computing base: the Lean kernel and its standard logical axioms, the Goose translator, the Go compiler and runtime, Grove's FFI models of the network and filesystem, the RDMA hardware model in \S\ref{sec:rdma}, and the underlying OS and hardware.
Outside the checkpointer, we trust the shared-memory handoff primitives between the trainer and checkpointer, the user's choice of checkpointed state~(1), and the encoder and decoder~(2) and~(4); \S\ref{sec:impl} reports trusted code size. \looseness=-1

\section{A Verified RDMA Library}
\label{sec:rdma}

Correct replication requires coordinating reads and writes to checkpoint buffers.
To achieve high replication throughput, \sysname uses one-sided RDMA, permitting the receiving NIC to write directly into a buffer the checkpointer can also access.
Because the NIC writes independently of the CPU, the proof must account for how NIC writes interleave with the checkpointer's memory accesses.

While prior work formalizes hardware-validated RDMA models~\cite{oopsla24-rdma} and verifies abstract synchronization libraries~\cite{esop26-rdma}, no work connects them to a real programming language. \sysname provides a verified RDMA library in separation logic, which is used for the checkpointer's replication.  
We present the library's interface and separation-logic specifications in \S\ref{subsec:rdma-spec}, formalize the underlying RDMA operational model in \S\ref{subsec:rdma-model}, and show how \sysname builds its verified data plane on top of this library in \S\ref{subsec:rdma-use}.

\subsection{Interface and Specifications}
\label{subsec:rdma-spec}

Our model extends Grove~\cite{sosp23-grove}, where each node has a heap modeling local CPU memory accessible only to its own threads.
Following standard RDMA semantics, we add a registered \emph{memory region} (MR) to each node, separate from its heap, where RDMA-accessible data resides.
Nodes access each other's MR over point-to-point \emph{queue pairs} (QP), each associated with a \emph{send queue}, a \emph{receive queue}, and a \emph{completion queue} (CQ) that reports finished operations.
For pure one-sided reads and writes, the sender posts requests to its send queue and the network cards access remote memory directly without notifying the receiver; when an operation carries an immediate value to notify the receiver, it consumes a pre-posted request from the receiver's receive queue and enqueues a completion into the receiver's CQ.

\begin{figure}[t]
  \centering
  \footnotesize
  \renewcommand{\arraystretch}{0.93}
  \setlength{\tabcolsep}{3pt}
  \begin{tabular}{@{}ll@{}}
    \toprule
    Operation & Description \\
    \midrule
    \texttt{ConnectRDMA(r) -> qp} & Connect to node \texttt{r} \\
    \texttt{AcceptRDMA(r) -> rq} & Accept a connection from \texttt{r} \\
    \midrule
    \texttt{qp.Put(s, d, n) -> id} & Write \texttt{n} words to the receiver \\
    \texttt{qp.Get(s, d, n) -> id} & Read \texttt{n} words from the receiver \\
    \texttt{qp.Wait(id)} & Wait for operation \texttt{id} \\
    \midrule
    \texttt{rq.PostRecv()} & Post a receive request \\
    \texttt{qp.PutImm(s, d, n, i) -> id} & Write, then notify the receiver \\
    \texttt{rq.WaitRecv() -> i, n} & Wait for the next notice \\
    \midrule
    \texttt{Load(a)}, \texttt{Store(a, v)} & Access a local word \\
    \bottomrule
  \end{tabular}
  \caption{The RDMA library interface.}
  \label{fig:rdma-api}
\end{figure}

Our Go RDMA library provides the callable operations summarized in Figure~\ref{fig:rdma-api}.
These operations are thin wrappers over InfiniBand verbs, and Goose maps calls to them to our RDMA operational model in Lean (\S\ref{subsec:rdma-model}).
We trust the wrappers, the mapping, and the model.
Against this model, we prove separation-logic Hoare-triple specifications (Figure~\ref{fig:rdma-specs}), allowing callers to verify RDMA programs without reasoning about the underlying hardware semantics.
Each specification $\{P\}\ \mathit{op}\ \{Q\}$ indicates that if the caller provides the resources in precondition~$P$, then $\mathit{op}$ executes safely and returns with the resources in postcondition~$Q$.
The separating conjunction $R_1 \ast R_2$ asserts that $R_1$ and $R_2$ hold over disjoint resources.
For MR, $(s, a) \mapsto_d \mathit{vs}$ asserts that address~$a$ on node~$s$ holds words~$\mathit{vs}$ with fractional ownership $d \in (0, 1]$ (\S\ref{subsec:v-challenges}).

To specify the RDMA semantics in Hoare triples, the key challenge is tracking who owns the source and destination memory while an asynchronous write is in flight.
We solve this with separate ghost tokens that independently track when the sender can reclaim its source buffer and when the receiver can reclaim its destination buffer.
For example, to call \texttt{Put}, the sender needs read ownership of $\mathit{src}$ and exclusive ownership of $\mathit{dst}$, which the receiver transfers logically via a shared invariant so the receiver's local accesses on~$r$ cannot race with the write.
Because \texttt{Put} returns immediately, it withholds both ownership assertions and returns two tokens instead: $\mathsf{pending}$ for $\mathit{src}$ and $\mathsf{claim}(\mathit{id})$ for $\mathit{dst}$.
On the sender, \texttt{Wait} consumes $\mathsf{pending}$ and restores the ownership of $\mathit{src}$.
On the receiver, because a plain \texttt{Put} delivers no signal, $\mathit{dst}$ remains inaccessible until the sender issues a \texttt{PutImm} on the same QP and \texttt{WaitRecv} produces a $\mathsf{written}(\mathit{id}')$ token.
Since writes on one QP take effect in order, combining $\mathsf{written}(\mathit{id}')$ with $\mathsf{claim}(\mathit{id})$ for any earlier write $\mathit{id} \le \mathit{id}'$ redeems exclusive ownership $(r, \mathit{dst}) \mapsto_1 \mathit{vs}$ of the updated memory.

\begin{figure}[t]
  \centering
  \footnotesize
  \renewcommand{\arraystretch}{0.92}
  \begin{tabular}{@{}p{\columnwidth}@{}}
    \toprule
    $\{\; (s, \mathit{src}) \mapsto_d \mathit{vs} \;\ast\; (r, \mathit{dst}) \mapsto_1 \mathit{ws} \;\}$ \\
    \quad \textbf{\texttt{id := qp.Put(src, dst, n)}} \\
    $\{\; \mathsf{pending}(\mathit{id}, \mathit{src}, d, \mathit{vs}) \;\ast\; \mathsf{claim}(\mathit{id}, \mathit{dst}, \mathit{vs}) \;\}$ \\
    \midrule
    $\{\; \mathsf{pending}(\mathit{id}, \mathit{src}, d, \mathit{vs}) \;\}$ \\
    \quad \textbf{\texttt{qp.Wait(id)}} \\
    $\{\; (s, \mathit{src}) \mapsto_d \mathit{vs} \;\}$ \\
    \midrule
    $\{\; \mathsf{True} \;\}$ \\
    \quad \textbf{\texttt{imm, len := rq.WaitRecv()}} \\
    $\{\; \exists \mathit{id}',\; \mathsf{notice}(\mathit{imm}, \mathit{len}, \mathit{id}') \;\ast\; \mathsf{written}(\mathit{id}') \;\}$ \\
    \midrule
    $\mathsf{claim}(\mathit{id}, \mathit{dst}, \mathit{vs}) \;\ast\; \mathsf{written}(\mathit{id}') \;\Longrightarrow\; (r, \mathit{dst}) \mapsto_1 \mathit{vs}$ \hfill ($\mathit{id} \le \mathit{id}'$) \\
    \bottomrule
  \end{tabular}
  \caption{Simplified Hoare-triple specifications for a queue pair between sender~$s$ and receiver~$r$.}
  \label{fig:rdma-specs}
\end{figure}

\subsection{Modeling RDMA}
\label{subsec:rdma-model}

The specifications in Figure~\ref{fig:rdma-specs} are proven subject to assumptions about RDMA behavior, called the operational model. This model is embedded inside Grove's foreign-function interface; we summarize the model's main features below.

\Para{Extending RDMA\textsuperscript{TSO}.}
We build on RDMA\textsuperscript{TSO}~\cite{oopsla24-rdma}, which models asynchronous \texttt{Put}, \texttt{Get}, and sender-side \texttt{Wait} operations.
The caller enqueues each operation, and the NIC advances it in the background.
For a \texttt{Put}, the NIC reads the source buffer and sends the data to the receiver, where writes on the same QP take effect in FIFO order.
Because a receiving NIC can acknowledge a \texttt{Put} before the data reaches remote memory, \texttt{Wait} may return while the remote write is still pending.
For a \texttt{Get}, the NIC reads remote memory and writes the result to the local buffer before \texttt{Wait} returns.

We extend the model with \texttt{PutImm}, \texttt{PostRecv}, and \texttt{WaitRecv} to expose write completion to the receiver.
After a \texttt{PutImm} finishes writing to remote memory, the NIC consumes a request that the receiver posted with \texttt{PostRecv} and enqueues a completion notification for \texttt{WaitRecv}.
FIFO ordering ensures that this notification also confirms completion of all earlier writes on the same QP.
We validate the extended model with the original RDMA\textsuperscript{TSO} litmus tests~\cite{litmus}
and additional tests for \texttt{PutImm} and receive queues.
Each litmus test is a small concurrent program that probes a memory-ordering edge case. 
We prove in Lean which outcomes the model allows or forbids and observe no forbidden outcomes when running the tests on InfiniBand NICs.

\begin{figure}[t]
  \centering
  \includegraphics[width=\linewidth]{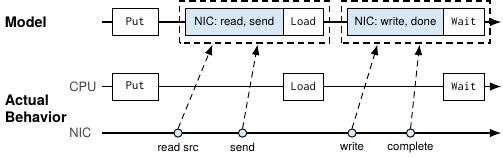}
  \caption{Catch-up transitions in Grove's FFI. Background NIC steps on real hardware (bottom) are batched right before the next FFI call (top, dashed boxes).}
  \label{fig:rdma-catchup}
\end{figure}

\Para{Catch-up transitions for the NIC.}
Integrating RDMA\textsuperscript{TSO} into Grove raises a modeling challenge: a real NIC advances queued operations asynchronously in the background, whereas Grove only steps Go threads. 
Our key observation is that pure Go operations between two FFI calls access only the local heap and can neither observe nor modify MR or QPs, so the exact timing of a background NIC step between FFI calls is unobservable. 
Exploiting this, we model the NIC via \emph{catch-up} transitions inside Grove's FFI without adding hardware threads (Figure~\ref{fig:rdma-catchup}): immediately before any FFI call (\texttt{Load}, \texttt{Store}, RDMA, network, or file), our model nondeterministically executes zero or more pending NIC transitions. 
Because proofs must hold for every nondeterministic choice, they cover every hardware interleaving while leaving Grove's Go thread semantics unchanged.

\subsection{Incorporating the RDMA Library}
\label{subsec:rdma-use}

\sysname uses our RDMA library to transfer checkpoint partitions directly between checkpointers' host memory.
Each checkpointer stores its bank slots in an MR and runs \texttt{Ship} and \texttt{Recv} built on this library, shown in Figure~\ref{fig:rdma-code}.
To avoid notifying the peer on every chunk, \texttt{Ship} sends all chunks of version~$v$ except the last with plain \texttt{Put}, sends the final chunk with \texttt{PutImm} carrying~$v$ as the end-of-partition marker, and calls \texttt{Wait} to block the sender. After \texttt{Wait} returns, the sender can take back the ownership and safely reclaim the bank slots. 
On the peer, \texttt{Recv} calls \texttt{WaitRecv} once to obtain the end-of-partition marker, thus confirming that every chunk of version~$v$ has arrived and redeeming every $\mathsf{claim}$ token back into exclusive slot ownership before recording a receipt.
Verifying \texttt{Ship} and \texttt{Recv} relies only on the Hoare-triple specifications in Figure~\ref{fig:rdma-specs}, isolating the underlying network model from the proof for the checkpointer's behavior. Incorporating one-sided RDMA operations into \sysname adds complexity. In \S\ref{subsec:bugs}, we show that it led to several bugs that escaped conventional testing, whereas our verification uncovered them.

\begin{figure}[t]
\begin{lstlisting}[style=apibox, mathescape=true, morekeywords={func,for,range}]
func Ship(qp QP, v uint64, body []Chunk, last Chunk) {
  // $\color{apicomment}\{(s,\mathit{src})\mapsto_d\mathit{vs} \;\ast\; (r,\mathit{dst})\mapsto_1\mathit{ws}\}$
  for _, p := range body {
    ids = append(ids, qp.Put(p.src, p.dst, p.len))
  }
  id := qp.PutImm(last.src, last.dst, last.len, v) // marker
  // holds $\color{apicomment}\mathsf{pending}(\mathit{id}) \ast \mathsf{claim}(\mathit{id})$ for every chunk
  for _, w := range append(ids, id) {
    qp.Wait(w) // restores $\color{apicomment}(s,\mathit{src})\mapsto_d\mathit{vs}$
  }
}

func Recv(rq RQ) {
  v, _ := rq.WaitRecv() // yields $\color{apicomment}\mathsf{written}(\mathit{id}')$
  // $\color{apicomment}\mathsf{claim}(\mathit{id}) \ast \mathsf{written}(\mathit{id}') \Longrightarrow (r,\mathit{dst})\mapsto_1\mathit{vs}$ ($\color{apicomment}\mathit{id} \le \mathit{id}'$)
  recordReceipt(peer, v)
}
\end{lstlisting}
\caption{Simplified RDMA replication code and proof outline in \sysname.}
\label{fig:rdma-code}
\end{figure}

\section{Evaluation}
\label{sec:eval}

We evaluate \sysname along two dimensions: (1) the implementation and proof effort required to build and verify the system, including bugs caught by verification (\S\ref{sec:impl}--\S\ref{subsec:bugs}), and (2) its runtime performance and failure recovery on LLM training workloads (\S\ref{sec:eval-setup}--\S\ref{sec:eval-exact}).

\subsection{Implementation and Proof Effort}
\label{sec:impl}
\sysname verifies the checkpointer implementation on top of the Grove framework~\cite{sosp23-grove}. The verified Go implementation comprises 2,668 lines for the checkpointer and 349 lines for its RDMA data plane. At the trusted boundary, our Grove/RDMA FFI wrapper is 912 lines, and the PyTorch plugin is 475 lines. Table~\ref{tab:proof-lines} breaks down the Lean proof by component. Overall, \sysname{} requires 11.9 lines of Lean proof per line of verified Go, within the range reported by Grove~\cite{sosp23-grove}, vMVCC~\cite{osdi23-vmvcc}, and GoJournal~\cite{osdi21-gojournal}.
Checking the Grove and \sysname{} Lean~4 proofs takes 41 minutes on 32 Intel Xeon Platinum 8592+ CPU cores (99 minutes including Iris and Perennial dependencies).%

\begin{table}[!t]
  \centering
  \small
  \renewcommand{\arraystretch}{0.93}
  \begin{tabular}{@{}lr@{}}
    \toprule
    Component & Lines of Lean \\
    \midrule
    Protocol layer & 6,838 \\
    Implementation layer & 21,940 \\
    RDMA data plane & 5,413 \\
    Top-level \& end-to-end theorems & 1,667 \\
    \textbf{\sysname total} & \textbf{35,858} \\
    \midrule
    Grove RDMA library & 4,309 \\
    \bottomrule
  \end{tabular}
  \caption{Lines of Lean proof by component.}
  \label{tab:proof-lines}
\end{table}

\subsection{Bugs Found During Verification}
\label{subsec:bugs}
To assess the value of formal verification, we first developed \sysname using conventional testing alone. Our tests included unit tests, simulator-based tests, and end-to-end fault-injection runs that kill processes and compare recovered data against the trainer's original state. 
Despite extensive testing, formal verification uncovered subtle concurrency and recovery bugs that these tests missed.
We highlight three such bugs, one each in replication, disk persistence, and recovery.

\Para{Premature RDMA write into a peer's slot (step~\circled{3}).}
To verify an RDMA \texttt{Put} to peer~$p$'s slot~$\mathit{dst}$ (Figure~\ref{fig:rdma-specs}), the sender must prove exclusive ownership $(p, \mathit{dst}) \mapsto_1 \mathit{ws}$, meaning $p$ is no longer accessing $\mathit{dst}$.
Initially, on an $L$-slot ring buffer, the sender shipped version~$v$ once its own watermark satisfied $v < \texttt{stable} + L$.
The proof failed because checkpointers advance \texttt{stable} asynchronously: the sender's \texttt{stable} does not guarantee that $p$'s \texttt{stable} has passed the old version $v - L$ in slot $v \bmod L$, so $p$ still held ownership of that slot.
For example, with $L = 2$, the sender's \texttt{stable} can reach version~2 and \texttt{Put} version~3 into slot~1 while~$p$ is still dumping or serving version~1 from slot~1; since \texttt{Put} bypasses $p$'s CPU, $p$ cannot reject it, causing a data race that corrupted checkpoints in live RDMA runs.
To fix it, each checkpointer tracks each peer~$p$'s last gossiped watermark in \texttt{heard}$[p]$ and ships version~$v$ only when $v < \min(\texttt{stable}, \min_p \texttt{heard}[p]) + L$.

\Para{Premature \texttt{stable} version advance (step~\circled{5}).}
\texttt{ckpt.mu}'s lock invariant (\S\ref{subsec:v-challenges}) requires that whenever an operation advances \texttt{stable} past version~$v$, it releases full ownership~$1$ of slot $v \bmod L$ for reuse before unlocking.
While \texttt{Dump} is writing~$v$ to disk, however, it holds a~$1/2$ read fraction until \texttt{Unpin}, leaving \texttt{ckpt.mu} with only~$1/2$.
The proof of the gossip-receiving operation therefore fails if \texttt{stable} advances past~$v$ before \texttt{Unpin}.
Advancing \texttt{stable} depends on two sources: receipts gossiped from peers and replicas completed locally on this checkpointer.
In our initial implementation, we withheld outgoing receipts for~$v$ and newer versions during \texttt{Dump}, but still counted locally completed replicas toward \texttt{stable}.
Once peers' receipts for $v + 1$ arrived, the gossip handler combined them with those locally counted replicas and advanced \texttt{stable} past~$v$ before \texttt{Unpin}; in live runs, the next gossip then carried this \texttt{stable} to peers, letting them overwrite slot $v \bmod L$ over RDMA mid-\texttt{Dump} and corrupting files.
We fixed the bug by withholding locally completed replicas from the local count as well, releasing them only inside \texttt{Unpin}.

\Para{Torn in-place recovery from a freed slot (step~\circled{6}).}
During memory recovery, a surviving checkpointer serves a requested version~$t$ directly from its RDMA bank slot.
In our proof, \texttt{ckpt.mu} holds read permission over slot $t \bmod L$ only while $t \ge \texttt{stable}$, because advancing \texttt{stable} transfers write ownership of that slot to the peer for a newer version $t + L$ (\S\ref{subsec:sd-replication}).
The proof rejected our initial recovery handler because it checked only that the slot metadata still marked~$t$ as completed, omitting the $t \ge \texttt{stable}$ check.
If a recovery request for~$t$ arrives after \texttt{stable} passes~$t$ but before the peer's \texttt{PutImm} updates the slot metadata to $t + L$, the handler streams slot $t \bmod L$ concurrently with the incoming RDMA \texttt{Put}, returning a torn mix of versions~$t$ and $t + L$.
We fixed the bug by requiring $t \ge \texttt{stable}$ before streaming the slot.

\subsection{Testbed and Baselines}
\label{sec:eval-setup}
Next, we evaluate \sysname's performance against multiple baselines. 
Our testbed uses 2 NVIDIA B200 GPUs and 32 AMD EPYC 9535 CPU cores on each of 4 bare-metal nodes in a Slurm cluster.
The machines are connected via 400~Gb/s ConnectX-7 NDR InfiniBand and mount a shared all-flash NFS file system.
Each machine runs CUDA~12.8, PyTorch~2.7, NCCL~2.26, DeepSpeed~0.16, and Go~1.26.
We evaluate \sysname on GPT-3 6.7B, LLaMA-2 7B, LLaMA-2 13B, and the mixture-of-experts model OLMoE-7B; Table~\ref{tab:models} summarizes their configurations.
We train the models on the C4 dataset in FP16 mixed precision with the AdamW optimizer. 

We compare \sysname against three baselines and a run without checkpointing.
\texttt{No-Checkpoint} trains without saving state to establish the throughput ceiling.
\texttt{Torch-Async}~\cite{torch-async-checkpoint} uses PyTorch's asynchronous distributed checkpointing, staging state to host memory and persisting it to storage in the background.
\texttt{CheckFreq}~\cite{fast21-checkfreq} pipelines in-memory snapshotting with background persistence and profiles the run online to select its checkpoint frequency.
\texttt{Gemini}~\cite{sosp23-gemini} checkpoints to the CPU memory of peer machines every iteration by interleaving replication traffic with training communication.

\begin{table}[t]
  \centering
  \small
  \setlength{\tabcolsep}{5pt}
  \begin{tabular}{@{}lrrrr@{}}
    \toprule
    Model & Params (B) & \#Layers & Hidden & Seq \\
    \midrule
    GPT-3 6.7B   & 6.66         & 32 & 4096 & 2048 \\
    LLaMA-2 7B   & 6.74         & 32 & 4096 & 4096 \\
    LLaMA-2 13B  & 13.02        & 40 & 5120 & 4096 \\
    OLMoE-7B     & 6.92 (1.28)  & 16 & 2048 & 4096 \\
    \bottomrule
  \end{tabular}
  \caption{Model configurations. OLMoE-7B uses 8 of its 64 experts per token (1.28B parameters with the shared layers).
 }
  \label{tab:models}
\end{table}%

\subsection{Comparison with Other Checkpointers}
\label{sec:eval-comparison}
\begin{figure*}[t]
  \centering
  \includegraphics[width=0.9\textwidth]{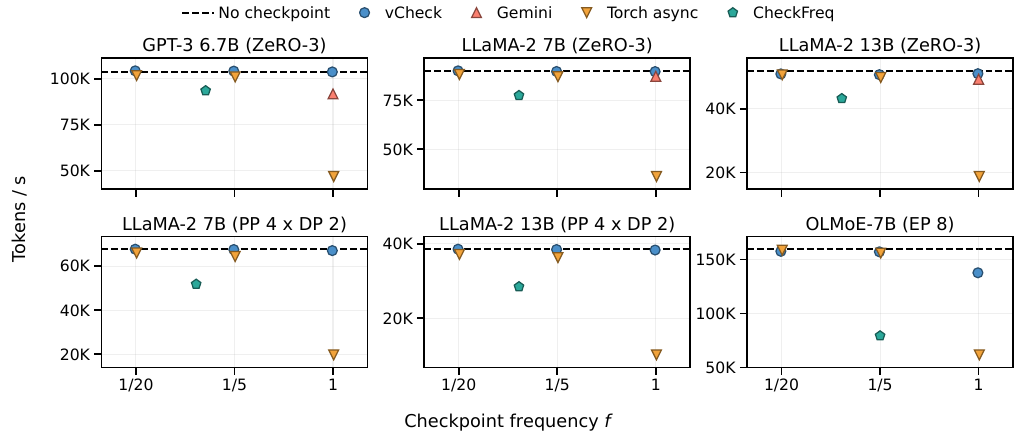}
  \caption{Training throughput versus checkpoint frequency across four models and three parallelism strategies. \sysname stays within 2\% of the no-checkpoint ceiling on all dense runs and matches or outperforms all baselines. }
  \label{fig:eval-main}
\end{figure*}

Figure~\ref{fig:eval-main} compares training throughput across checkpoint frequencies and parallelism strategies.
Along the x-axis, we evaluate checkpointing every 20, 5, and 1 iterations at frequencies $f \in \{1/20, 1/5, 1\}$, while the dashed line marks \texttt{No-Checkpoint}.
Both \sysname and \texttt{Torch-Async} run across all three frequencies; \texttt{CheckFreq} runs at the single frequency selected by its online profiler; and \texttt{Gemini} supports only per-iteration checkpointing.
Because \sysname operates behind a parallelism-agnostic byte interface, it supports all three parallelism modes without modification, whereas \texttt{Gemini} relies on ZeRO-3's collective schedule to interleave replication and therefore appears only in the top row.
Neither \sysname nor \texttt{Gemini} persists to disk in this comparison; we evaluate disk persistence next in \S\ref{sec:eval-persist}.

Across all dense models, \sysname sustains throughput within 2\% of \texttt{No-Checkpoint} even when checkpointing every iteration.
On OLMoE-7B, \sysname incurs only 0.6\% overhead when checkpointing every 5 iterations and 23\% every iteration.
This is because MoE's all-to-all communication saturates PCIe bandwidth and contends with device-to-host checkpoint copies.
\texttt{Torch-Async} matches \sysname when checkpointing every 20 iterations, but with per-iteration checkpointing, background storage writes fall behind and stall host staging buffers, reducing throughput by 55--74\% ($2.2$--$3.8\times$ lower than \sysname).
\texttt{CheckFreq} profiles online to checkpoint every 5--7 iterations, yet synchronous staging and disk contention leave its throughput 10--50\% below \sysname.
Under ZeRO-3 with per-iteration checkpointing, \sysname matches \texttt{Gemini} on LLaMA-2 7B and 13B and achieves 13\% higher throughput on GPT-3 6.7B.

\subsection{Overheads of Persisting Checkpoints}
\label{sec:eval-persist}
\begin{figure}[t]
  \centering
  \includegraphics[width=0.85\linewidth]{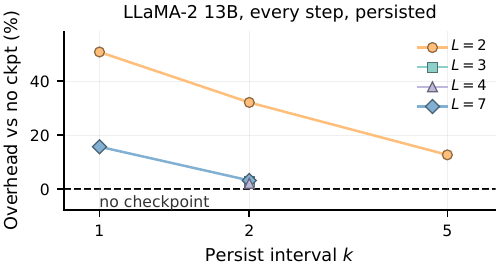}
  \caption{Step-time overhead when persisting every $k$-th version to disk across ring lengths~$L$ on LLaMA-2 13B.}
  \label{fig:eval-persist}
\end{figure}%

Figure~\ref{fig:eval-persist} shows the step-time overhead of disk persistence on LLaMA-2 13B under ZeRO-3.
\sysname checkpoints to memory every iteration, and each checkpointer writes its local partition to disk every $k$-th version.
We vary the persist interval $k$ and the ring length $L$.
With $L = 2$, the overhead is substantial: 51\% at $k = 1$, 32\% at $k = 2$, and 12\% at $k=5$.
With $L = 3$, it drops to 3\% at $k = 2$.
Lengthening the ring further, to $L = 4$ or~$7$, yields the same 3\% overhead at $k = 2$; we explain why in \S\ref{sec:eval-overlap}.

\subsection{Overlapping Checkpointing with Training}
\label{sec:eval-overlap}
\begin{figure}[t]
  \centering
  \begin{subfigure}{\columnwidth}
    \centering
    \includegraphics{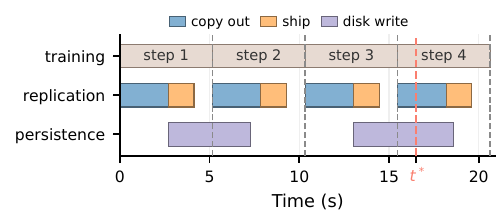}
    \caption{Pipeline timeline across four steps ($k = 2$)}
    \label{fig:eval-breakdown-timeline}
  \end{subfigure}\\[3pt]
  \begin{subfigure}{\columnwidth}
    \centering
    \includegraphics{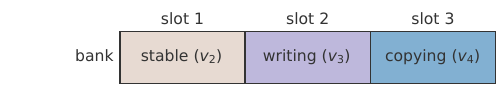}
    \caption{Bank state at time~$t^*$ ($L = 3$)}
    \label{fig:eval-breakdown-bank}
  \end{subfigure}
	\caption{\sysname's pipeline across consecutive steps.}
  \label{fig:eval-breakdown}
\end{figure}%

\begin{figure}[!t]
  \centering
  \includegraphics[width=0.85\linewidth]{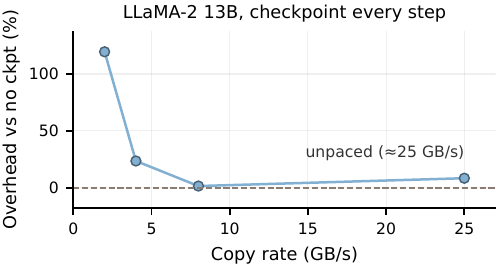}
  \caption{Step-time overhead versus device-to-host copy rate on LLaMA-2 13B (ZeRO-3, checkpointing every iteration).}
  \label{fig:eval-overlap-pcie}
\end{figure}%

To explain why both tiers incur minimal overhead in \S\ref{sec:eval-comparison} and \S\ref{sec:eval-persist}, Figure~\ref{fig:eval-breakdown-timeline} traces four consecutive steps on LLaMA-2 13B (ZeRO-3), checkpointing every step in memory and persisting every $k = 2$ steps.
Because one slot in each $L$-slot bank retains the latest stable version, a version's entire lifecycle must finish within $L - 1$ steps before its slot is freed.
Within each 5.16~s step, copying a version out of the GPU into its slot (2.70~s) and RDMA replication (1.43~s) finish in 4.1~s, so without disk persistence each version finishes within a single step and never stalls training.
On persisted steps (steps~1 and~3), however, the background disk write extends into the next step: at time~$t^*$ during step~4, Figure~\ref{fig:eval-breakdown-bank} shows slot~1 retaining the latest stable version $v_2$, slot~2 still pinned writing $v_3$ to disk, and slot~3 receiving the incoming copy of $v_4$.
Consequently, $L = 2$ stalls waiting for disk dump, whereas $L = 3$ hides the entire pipeline off the critical path, leaving no further stalls for $L > 3$ to eliminate.

\Para{Pacing GPU-to-host copies.} Even when stages hide behind training, checkpointing still shares PCIe links with training.
PCIe bandwidth is the primary bottleneck in our runs, as unpaced device-to-host copies burst at link rate ($\approx$25~GB/s) and contend with ZeRO-3 collectives.
On LLaMA-2 13B with per-iteration checkpointing (Figure~\ref{fig:eval-overlap-pcie}), unpaced bursts incur 8\% step-time overhead, whereas pacing at 8~GB/s cuts overhead below 2\%.
A copy must average $\approx$4~GB/s to finish within one step; at or below this rate, copies fall behind and overhead rises to 24\% (4~GB/s) and 120\% (2~GB/s).
In practice, we set the rate via $\mathrm{clamp}(\lceil 2S / T \rceil,\, 1,\, 40)$~GB/s (partition size $S$~GB, uncheckpointed step time $T$~s), spreading each copy across roughly half a step.

\subsection{Empirically Testing Exact Recovery}
\label{sec:eval-exact}
\begin{figure}[!t]
  \centering
  \includegraphics[width=0.85\linewidth]{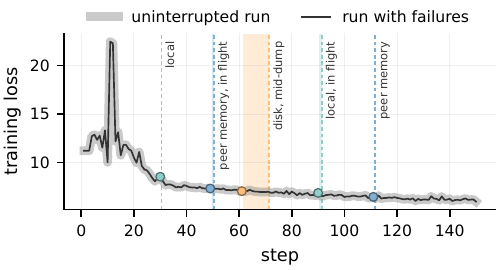}
  \caption{End-to-end exact recovery across five injected failures during a 150-step LLaMA-2 7B (ZeRO-3) training run. Dashed lines mark failure points, dots mark the restored versions, and shaded regions indicate steps rolled back.}
  \label{fig:eval-exact}
\end{figure}%

While our proof establishes \ckptgoal for the checkpointer across all interleavings, the end-to-end \eegoal theorem still requires the premises on the training stack and the trusted glue (\S\ref{subsec:v-chain}). 
We now validate that the full system satisfies these premises and achieves \eegoal on a live training run across local memory, peer memory, and disk. 
We train LLaMA-2 7B with ZeRO-3 for 150 steps with deterministic execution, checkpointing every step in memory ($m=2$) and dumping to disk every 10 steps ($k=10$). 
We inject five failures across all failure classes, as shown in Figure~\ref{fig:eval-exact}: (1) killing a trainer twice and recovering from local memory at steps~30 and~91, (2) killing both a trainer and its checkpointer twice and recovering from peer memory at steps~50 and~111, and (3) killing the entire cluster mid-dump at step~71 and recovering from disk at step~61. 
Across all 150 steps, the run with failures reproduces the uninterrupted run: the two loss curves overlap throughout, and after every step the full training states of the two runs are identical.

\section{Related Work}
\label{sec:related-work}

\Para{Formal verification framework.}
\sysname builds on a line of foundational verification frameworks that began with Rocq~\cite{rocq9}.
Iris~\cite{iris} provides a higher-order concurrent separation logic.
Perennial~\cite{sosp19-perennial} extends Iris with crash-safety reasoning and, through Goose~\cite{goose}, applies it to Go programs.
Grove~\cite{sosp23-grove} further adds distributed-systems primitives such as RPCs, replicated state machines, and leases.
We verify \sysname in Lean~4 atop a Lean port of Grove.
\sysname{}'s proof methodology, however, is not tied to Grove.
In principle, it applies equally to other frameworks, including Dafny~\cite{dafny}, IronFleet~\cite{sosp15-ironfleet}, Verdi~\cite{pldi15-verdi}, and Verus~\cite{oopsla23-verus}.

\Para{Fault-tolerant LLM training.}
Large-scale LLM training must tolerate various failures.
Existing work falls into two classes: checkpoint-based and checkpoint-free approaches.
Checkpoint-free approaches tolerate failures by exploiting existing redundancy in the training job.
Bamboo~\cite{nsdi23-bamboo} has each pipeline node redundantly compute its neighbor's layers and take over when the neighbor is preempted.
ReCycle~\cite{sosp24-recycle} exploits data parallelism to reroute a failed node's micro-batches to its peers without stalling the pipeline.
FleetIQ~\cite{fleetiq} exploits network path redundancy.
When a NIC or link flaps, it reroutes traffic over healthy paths, masking the failure from the training framework.
Oobleck~\cite{sosp23-oobleck} precomputes pipeline templates to reconfigure training after node failures and recovers lost model state from surviving pipeline replicas.
Checkpoint-free approaches are attractive, but each applies only to specific deployment settings.
Therefore, general fault tolerance for LLM training still requires checkpoint-based approaches.

\Para{Efficient checkpointing implementation.}
Prior work makes frequent checkpointing affordable in two ways.
One line overlaps persistence with training.
CheckFreq~\cite{fast21-checkfreq} pipelines snapshotting with the next iteration, DataStates-LLM~\cite{datastates-llm} lazily copies model and optimizer states to host memory and then to storage, PyTorch's asynchronous checkpointing~\cite{torch-async-checkpoint} adopts the same staging pattern, and ByteCheckpoint~\cite{nsdi25-bytecheckpoint} adds a parallelism-agnostic checkpoint format.
A second line, including Gemini~\cite{sosp23-gemini}, PHOENIX~\cite{phoenix}, Swift~\cite{swift}, and Just-In-Time Checkpointing~\cite{eurosys24-jit-checkpoint}, keeps checkpoints in memory and replicates each node's state to its peers to tolerate crashes.
Checkmate~\cite{nsdi26-checkmate} replicates gradients through programmable switches to shadow servers that reconstruct the checkpoint state; it incurs negligible overhead but depends on special hardware.
\sysname is inspired by these works, but aims for both high performance and guaranteed correctness.
Whereas all prior systems optimize for speed and validate their designs by testing alone, \sysname establishes its correctness with a machine-checked proof.

\section{Conclusion}
\label{sec:conclusion}

We present \sysname, the first formally verified checkpointer for LLM training that provides both correctness and performance.
\sysname combines the efficiency of asynchronous checkpointing with a machine-checked proof of its Go implementation.
The proof guarantees that recovery from memory or disk returns exactly the bytes each trainer submitted for the same checkpoint version.
Our evaluation shows that \sysname matches or outperforms state-of-the-art unverified checkpointers even when checkpointing every iteration. \looseness=-1

\bibliographystyle{plain}
\bibliography{ref}

\end{document}